\documentclass[10pt,leqno]{amsart}
\usepackage{graphicx}
\usepackage{indentfirst}

\usepackage{amssymb,amsmath}
\usepackage{xcolor,soul,paralist,hyperref,titlesec}
\usepackage{booktabs,tabularx,array,adjustbox}
\usepackage{tikz,colortbl}
\usetikzlibrary{arrows.meta,calc}

\newif\ifhighlight
\highlighttrue
\definecolor{chgblue}{rgb}{0.0,0.25,0.75}
\ifhighlight
  
  \newcommand{\del}[1]{{\color{red}\st{#1}}}
  
  \newcommand{\chgnote}[1]{\marginpar{\raggedright\tiny\color{chgblue}#1}}
  \newcommand{\chgin}[1]{\,{\color{chgblue}\tiny[#1]}}
\else
  
  \newcommand{\del}[1]{}
  
  \newcommand{\chgnote}[1]{}
  \newcommand{\chgin}[1]{}
\fi
\setstcolor{red}

\titleformat{\section}{\normalfont\large\bfseries}{\thesection.}{0.6em}{}
\titleformat{\subsection}{\normalfont\normalsize\bfseries}{\thesubsection}{0.6em}{}
\titlespacing*{\section}{0pt}{2.4ex plus .5ex minus .2ex}{1.2ex plus .2ex}
\titlespacing*{\subsection}{0pt}{2ex plus .4ex minus .2ex}{1ex plus .2ex}

\hypersetup{ colorlinks=true, linkcolor=black, filecolor=black, urlcolor=black, citecolor=black }

\newcolumntype{Y}{>{\raggedright\arraybackslash}X}
\newcolumntype{L}[1]{>{\raggedright\arraybackslash}p{#1}}

\tikzset{
  fbx/.style={draw=black!70, rounded corners=2.5pt, line width=0.5pt, font=\scriptsize,
              align=center, inner sep=2.5pt, top color=white, bottom color=black!14,
              execute at begin node={\hyphenpenalty=10000 \exhyphenpenalty=10000 }},
  fchg/.style={fbx, top color=yellow!18, bottom color=yellow!42},
  fdarkchg/.style={fdark, draw=yellow!70!orange, line width=1.2pt},
  fdarknchg/.style={fdarkn, draw=yellow!70!orange, line width=1.2pt},
  fdark/.style={fbx, draw=black, top color=black!65, bottom color=black!92, text=white,
                font=\scriptsize\bfseries},
  fdarkn/.style={fbx, draw=black, top color=black!70, bottom color=black!95, text=white},
  fmid/.style={fbx, draw=black, top color=black!50, bottom color=black!72, text=white,
               font=\scriptsize\bfseries},
  fbar/.style={fbx, draw=black!80, top color=black!4, bottom color=black!22},
  fhitl/.style={fbx, draw=black!80, top color=black!10, bottom color=black!32},
  fgen/.style={fbx, top color=black!6, bottom color=black!26},
  fopt/.style={fbx, dashed, line width=0.8pt},
  ftest/.style={fbx, draw=black, line width=1pt},
  fthick/.style={fbar, draw=black, line width=1pt},
  fpill/.style={fbx, rounded corners=4pt, font=\tiny, inner sep=2pt, minimum height=0.34cm,
                top color=black!3, bottom color=black!10},
  badge/.style={circle, draw=black!70, fill=white, inner sep=1pt, line width=0.5pt},
  flow/.style={-{Stealth[length=1.8mm]}, line width=0.7pt, black!80},
  back/.style={-{Stealth[length=1.8mm]}, dashed, line width=0.7pt, black!80},
  hint/.style={-{Stealth[length=1.6mm]}, densely dotted, line width=0.7pt, black!50}
}
\ifhighlight\else\tikzset{fchg/.style={fbx}, fdarknchg/.style={fdarkn}, fdarkchg/.style={fdark}}\fi
\definecolor{slatedark}{HTML}{34506A}
\definecolor{slatemid}{HTML}{6F8BA6}
\definecolor{slateline}{HTML}{4A6178}
\definecolor{slatedeep}{HTML}{2C4257}
\definecolor{slatelight}{HTML}{C8D5E2}
\definecolor{slategen}{HTML}{B7C8D9}
\definecolor{slatetop}{HTML}{F4F7FA}
\tikzset{
  fapp/.style={fbx, draw=slateline, top color=slatetop, bottom color=slatelight},
  fappgen/.style={fbx, draw=slateline, top color=slatetop!70!slategen, bottom color=slategen},
  fapptest/.style={fapp, draw=slatedeep, line width=1pt},
  fapph/.style={fbx, draw=slatedeep!80!black, top color=slatemid, bottom color=slatedark, text=white,
                font=\scriptsize\bfseries}
}
\newcommand{\pers}{\tikz[baseline=-0.5ex]{%
  \draw[line width=0.45pt, black!85] (0,0.07) circle (0.045);
  \draw[line width=0.45pt, black!85] (-0.09,-0.06) arc (180:0:0.09 and 0.11);}}

\makeatletter
\renewcommand{\@setauthors}{%
  \begingroup
  \centering\small\normalfont
  \def\and{\unskip,\space}%
  \authors\par
  \nobreak\smallskip
  {\itshape High Tech, ICT Group, The Netherlands\par}
  \nobreak
  {\footnotesize\{enkhzol.dovdon, marc.hutten, cor.stienstra, marco.boeve\}@ict.nl\par}
  \endgroup
}
\makeatother

\begin{document}

\nocite{demirer2026writing,speckit,walsh,nitin2026automating,yang2024vert,barr2014oracle,galster2026harness,anthropic,agenticdevops,diggs2024leveraging, feathers2004working, fowler,ictcoi}

\title[AI-Assisted Legacy Software Modernization]{A Specification-Driven Framework for AI-Assisted Legacy Software Modernization: Understand, Modernize, Validate}

\author[E. Dovdon]{Enkhzol Dovdon}

\author[M. Hutten]{Marc Hutten}

\author[C. Stienstra]{Cor Stienstra$^{*}$}

\author[M. Boeve]{Marco Boeve$^{*}$}


\begin{abstract}
AI coding agents can multiply the coding activity without comparable gains in the shipped software. Legacy modernization compounds this challenge: teams must recover institutional knowledge and establish which behaviors to preserve before they can trust a replacement. We present an innovative specification-driven framework organized around three pillars: \emph{understand before modernizing}, \emph{modernize with AI}, and \emph{validate with confidence}. It combines evidence-linked reverse engineering, explicit rules for resolving conflicting requirements and retiring defects, and module-by-module generation with executable acceptance gates. We implement it through agent harness engineering: custom agents, skills and prompts guide the model, while validators, gates, milestone orchestration and a delivery pipeline check its work and keep state across an agentic software development lifecycle (SDLC). Archived legacy outputs serve as a two-stage test oracle, guiding development while an unseen set checks the completed application. Applied to an industrial VB6 sizing tool, the framework delivered a modular .NET~10 desktop application with traceable specifications and more than 1,500 automated tests on synthetic and archived legacy data. Engineers made the decisions and verified each gate, while orchestrated agents did most of the analysis, generation and repair. After alpha testing with the customer, a release test replayed 19 unseen legacy cases through the modernized application. The calculation core reproduced every archived stage temperature, and the few other differences traced to inferred reference data, an unrecorded operator step, and one deliberate departure. The application then successfully passed the customer's acceptance test. The case documents its challenges, lessons, and limits, including the continuing role of human judgment.
\end{abstract}

\maketitle

\let\thefootnote\relax
\footnotetext{$^{*}$Corresponding authors.}

\section{Introduction}\label{sec:intro}

Many industrial and enterprise organizations rely on decades-old software whose business and engineering rules lack complete, up-to-date documentation. Modernization must recover this institutional knowledge while renewing the software that carries it. Applying generative AI to legacy redevelopment can accelerate code production without resolving the challenging question of whether the replacement is reliable. In a study of more than 100,000 GitHub developers, Demirer, Musolff and Yang~\cite{demirer2026writing} report cumulative increases of up to 240\% in commits but only 30\% in releases, with no corresponding increase in total usage across four software marketplaces. Their findings place review, integration, and quality assurance at the center of the delivery challenge.

In brownfield modernization, the challenge begins before generation: the requirements themselves must be recovered and checked. Source files, templates, and historical outputs may be the most reliable record of behavior, yet mix domain rules with workarounds and defects. Specification-driven tools such as the GitHub Spec Kit~\cite{speckit} and AWS Kiro~\cite{aws2026kiro} help organize development from stated requirements; they do not, on their own, establish what an undocumented system should retain. Parity-first conversion risks preserving obsolete structure and bugs~\cite{walsh}, while verified transpilation methods depend on executable reference programs or tests~\cite{nitin2026automating,yang2024vert} that may be unavailable.

We address this gap with a specification-driven framework built around three pillars: \emph{understand before modernizing}, \emph{modernize with AI}, and \emph{validate with confidence}. To put it into practice, we developed an engineering workflow, inspired by the GitHub Spec Kit, that combines custom agents, skills, and prompts with structural validators, architecture and planning artifacts, milestone orchestration, and a build-and-delivery pipeline. In current terms, this workflow is an \emph{agent harness}, everything around the model that steers it and checks its work \cite{galster2026harness,anthropic}, and it carries the project through an \emph{agentic SDLC}, in which agents work in every phase while people steer and accept \cite{agenticdevops}. Evidence-linked specifications establish the basis for change, and a project constitution determines which requirements govern and which defects to retire. Each module must pass build, test, and architecture gates before the dependent work proceeds, while archived outputs guide development, and a held-out set provides final validation.

We applied the framework in an industrial case study and successfully rebuilt an undocumented VB6 engineering sizing tool as a modular .NET~10 application. The engineers directed the work and accepted each milestone, while AI performed analysis, generation, and bounded repair. The delivered application has traceable specifications, more than 1,500 passing automated tests, and agreement with 19 unseen legacy cases, and it has passed acceptance testing with the customer. The paper makes two contributions: a harness-based workflow that links recovered evidence to acceptance decisions, and an industrial case that shows where this workflow succeeded and where it needed correction, with the evidence needed to check both. The remainder of this paper presents the framework in Section~\ref{sec:method}, the industrial case study in Section~\ref{sec:case}, and the conclusions in Section~\ref{sec:conclusion}.

\section{Methodology}\label{sec:method}

Our starting point is that modernizing a legacy engineering tool is first a problem of recovering knowledge and only then a problem of generating code. An assistant that translates code without recovering its unwritten rules copies the old structure, defects included, into a new language \cite{walsh}. Language models document old code well enough to be useful \cite{diggs2024leveraging}, but generated code needs a strong verification layer, or verification becomes the bottleneck \cite{demirer2026writing}. Hence the framework: understand the legacy application first, generate the new one in small parts tested one at a time, and accept each part on evidence rather than on a model's word.

\subsection{Overview}\label{sec:overview}

\begin{figure}[t]
\centering
\begin{adjustbox}{max width=\linewidth}
\begin{tikzpicture}
\node[fdark, minimum width=13.5cm, minimum height=0.93cm, font=\footnotesize\bfseries] (ttl) at (6.75,-0.46) {Spec-Driven Legacy Modernization Framework};
\node[fbar, minimum width=5.5cm, minimum height=0.93cm, text width=5.2cm, align=left] (leg) at (2.75,-2.31) {\textbf{Legacy knowledge:} source code, legacy report outputs, new requirements};

\node[fdark, minimum width=4.0cm, minimum height=1.07cm, text width=3.7cm] (p1) at (2.0,-3.68) {Pillar 1\\Understand before modernizing};
\node[fdark, minimum width=4.0cm, minimum height=1.07cm, text width=3.7cm] (p2) at (6.75,-3.68) {Pillar 2\\Modernize with AI};
\node[fdark, minimum width=4.0cm, minimum height=1.07cm, text width=3.7cm] (p3) at (11.5,-3.68) {Pillar 3\\Validate with confidence};

\node[fbx, minimum width=4.0cm, minimum height=1.26cm, text width=3.7cm] (a1) at (2.0,-5.25) {AI-assisted reverse engineering: extraction agents and validator};
\node[fbx, minimum width=4.0cm, minimum height=1.26cm, text width=3.7cm] (a2) at (2.0,-6.81) {As-is functional specification with evidence-linked records};
\node[fopt, minimum width=4.0cm, minimum height=1.26cm, text width=3.7cm] (a3) at (2.0,-8.36) {Functional design: keep, change or remove};

\node[fbx, minimum width=4.0cm, minimum height=1.26cm, text width=3.7cm] (b1) at (6.75,-5.25) {Architecture and constitution: source authority, defect policy};
\node[fbx, minimum width=4.0cm, minimum height=1.26cm, text width=3.7cm] (b2) at (6.75,-6.81) {Spec $\rightarrow$ plan $\rightarrow$ tasks: modules, milestones, quality gates};
\node[fbx, minimum width=4.0cm, minimum height=1.26cm, text width=3.7cm] (b3) at (6.75,-8.36) {Orchestrated AI agents generate code and tests, module by module};

\node[fbx, minimum width=4.0cm, minimum height=1.26cm, text width=3.7cm] (c1) at (11.5,-5.25) {Module gate (verification): spec-derived tests, guiding-set parity, architecture rules};
\node[fbx, minimum width=4.0cm, minimum height=1.26cm, text width=3.7cm] (c2) at (11.5,-6.81) {Evidence record per milestone};
\node[fbx, minimum width=4.0cm, minimum height=1.26cm, text width=3.7cm] (c3) at (11.5,-8.36) {Final validation: unseen legacy cases and human acceptance};

\node[fhitl, minimum width=8.75cm, minimum height=1.15cm, text width=8.4cm, align=left] (hitl) at (4.375,-10.38) {\textbf{Human in the loop:} domain experts review when available; engineers decide and accept each gate.};
\node[fmid, minimum width=4.0cm, minimum height=1.15cm, text width=3.7cm] (out) at (11.5,-10.38) {Modern application, tests, documentation, installer};

\node[fthick, minimum width=13.5cm, minimum height=1.22cm, text width=13.2cm, align=left] (qg) at (6.75,-12.08) {\textbf{Spec-based quality gates:} acceptance criteria, source-authority rules and comparison tolerances from the spec are run as automated tests. A gate passes only when its tests actually run and pass, not when the AI agent says the work is done. A passed gate verifies conformance to the spec; it does not by itself validate behavior.};
\node[fdark, minimum width=13.5cm, minimum height=1.22cm, text width=13.2cm, align=left] (ci) at (6.75,-13.67) {\textbf{Our implementation (replaceable), an agentic SDLC with CI:} agents run extract $\rightarrow$ specify $\rightarrow$ plan $\rightarrow$ tasks $\rightarrow$ implement $\rightarrow$ check; CI runs build, tests and architecture checks and packages the installer. A failed check is repaired, then escalated to the engineer.};

\draw[flow] (leg.south -| p1.north) -- (p1.north);
\draw[flow] (p1.east) -- (p2.west);
\draw[flow] (p2.east) -- (p3.west);
\draw[flow] (p1.south) -- (a1.north);
\draw[flow] (a1.south) -- (a2.north);
\draw[flow] (a2.south) -- (a3.north);
\draw[flow] (p2.south) -- (b1.north);
\draw[flow] (b1.south) -- (b2.north);
\draw[flow] (b2.south) -- (b3.north);
\draw[flow] (p3.south) -- (c1.north);
\draw[flow] (c1.south) -- (c2.north);
\draw[flow] (c2.south) -- (c3.north);
\draw[flow] (c3.south) -- (out.north);
\draw[hint] (hitl.north -| a3.south) -- node[midway, fill=white, inner sep=1pt, font=\tiny\itshape, text=black!60] {Review, if available} (a3.south);
\draw[back] (hitl.north -| b3.south) -- node[midway, fill=white, inner sep=1pt, font=\tiny] {Decide} (b3.south);
\draw[back] (c1.west) -- ($(c1.west)+(-0.375,0)$) -- node[midway, fill=white, inner sep=1pt, font=\tiny, rotate=90] {Failed gate: repair or clarify} ($(b3.east)+(0.375,0)$) -- (b3.east);
\end{tikzpicture}
\end{adjustbox}
\caption{The framework in three pillars. Solid arrows show the order of work. Module gates verify each module as it is built; final validation runs once, on the completed application. Dashed arrows show where people decide and where a failed gate sends the work back to generation. The dotted arrow marks a review that is welcome but optional. All boxes above the bottom bar are framework steps; the bottom bar shows how we implemented them (Section~\ref{sec:case}).}
\label{fig:framework}
\end{figure}
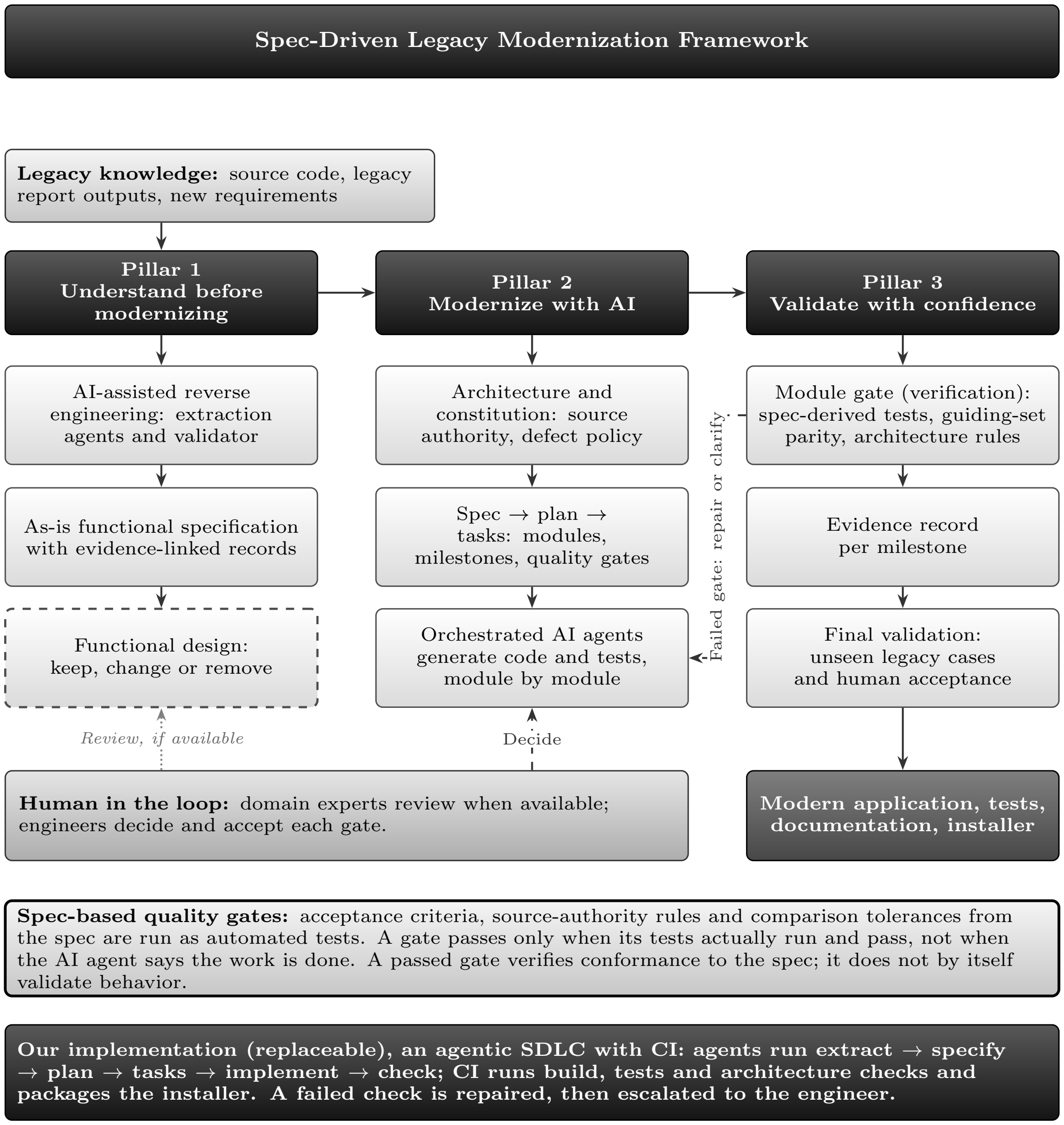

Figure~\ref{fig:framework} shows the framework. Legacy knowledge (source code, legacy report outputs and new requirements) enters the first pillar, whose products feed the second, where the application is specified, planned, and generated module by module. The third pillar checks every module before work continues and, at the end, checks the whole against held-out cases that generation never saw. The pillars cover the seven phases that ICT Group proposes for AI-assisted modernization: discovery, reverse engineering, and requirements engineering (Pillar~1), architecture and AI-assisted development (Pillar~2), and verification and deployment (Pillar~3).

We describe the method at two levels. The \emph{framework} comprises the steps, artifacts and checks a team must reproduce, independent of tool, language or model. Our \emph{implementation} is one way to carry them out; its toolchain, agents, models, pass rule and retry budget can be replaced.

In our implementation, the framework is realized as an \emph{agent harness}, the guides, sensors and state around a coding agent's model \cite{galster2026harness}. The agent runtime supplies the inner harness (tool calls, permissions, context); we engineered the outer harness for brownfield modernization. Its guides (feedforward) are the constitution, specifications, custom agents, skills and prompts; its sensors (feedback) are mainly computational (validators, tests, architecture rules) and occasionally inferential (a review agent); and its state lives in milestone and evidence files rather than in the model's context, as in harnesses for long-running agents \cite{anthropic}. Across the pillars, the harness carries an agentic SDLC, an emerging industry term \cite{agenticdevops} rather than a standardized process model. An agent harness is also distinct from a test harness, which drives the code under test.

Two rules apply throughout. A model's statement that its work is finished does not constitute passing a gate; only an executed command with a pass rule is. And people decide what carries business risk, while AI does the production work around those decisions. AI \emph{assists} with analysis and proposals that an engineer reviews, \emph{drives} code and test generation inside boundaries that an engineer accepts, and works \emph{agentically} up to defined approval points. The first pillar is mostly assisted, generation in the second is driven, and the bounded repair loop after a failed gate is the main agentic element.

\subsection{Pillar 1: understand before modernizing}\label{sec:pillar1}

An \emph{extraction agent}, designed for brownfield work in which the code is the only source of truth, processes the legacy code one work unit (a form, a module, a group of procedures, a service, or a database component) at a time. It writes records of behavior, rules, data, and interactions, each linked to the code from which it was derived and given a confidence level. In our implementation, the content follows requirements-engineering conventions (a software requirements specification structure, an organizational documentation standard, and Gherkin scenarios), so it can feed a specification-driven toolchain directly, and a \emph{validator} script checks structure and evidence links mechanically. The merged records form the \emph{as-is functional specification}. Designed from code alone, it describes what the tool does, including accidents, and keeps a list of open questions where a behavior may be either a rule or a defect.

The \emph{functional design} then states for each element whether the new system keeps, changes, or removes it, and records the customer's scope decisions, such as dropping a database. Where the legacy tool calculates, a short executable model of the described method can be run against available reference results; a mismatch is a cheap early sign that the description is incomplete.

A domain expert's review of the design is welcome but optional: the design is an AI-written hypothesis, correctness is anchored on the legacy outputs used in the third pillar, and experts are often unavailable because the original authors have left and the customer's engineers are committed elsewhere. With an expert, errors are removed at the cheapest point; without one, legacy outputs carry more of the burden, and engineers record the decisions that a reviewer would have confirmed.

\subsection{Pillar 2: modernize with AI}\label{sec:pillar2}

The target architecture (layers, dependency direction, cross-cutting mechanisms) is written down first. A \emph{constitution} follows, a short set of rules that every later artifact must obey. It ranks the sources of requirements (architecture, as-is specification, functional design, customer decisions, and legacy artifacts) per area, and its defect policy excludes behavior characterized as a legacy defect unless a person decides otherwise. Conflicts then resolve in the same way every time, and a rule change enters as a dated amendment instead of a silent edit.

A specification-driven toolchain, in our case inspired by the GitHub Spec Kit \cite{speckit}, turns these documents into a plan of assemblies and milestones, each with its tasks, its own test project, a gate, and an evidence file. Instead of asking a model for an application, we ask it for one part together with its tests, \emph{module by module} in the dependency order of the architecture, from a dependency-free core to the user interface and packaging. Each part is verified before anything depends on it, much of it headless on an inexpensive build host. Inside a milestone, we modified the order: contracts and ports, test support, tests (which must initially fail for the expected reason), models, services, adapters or views, wiring, gate. An orchestration agent runs one milestone at a time, stops at its gate, and, after an interruption, resumes at the first unfinished gate. The first milestone adds a mandatory review stop, so that code conventions are settled before they are repeated.

Models and reasoning effort are matched to the cost of an undetected error: the strongest model where a mistake propagates (constitution, plan, core code), a mid-tier model for bounded, validator-checked work such as extraction, and a lower setting for one-file changes. No model grades its own work. We did not compare models, so this is a working rule and not a result.

\subsection{Pillar 3: validate with confidence}\label{sec:pillar3}

Acceptance criteria, source-authority rules, and comparison tolerances from the specification become automated tests, and a \emph{gate} is a set of commands with a pass rule; ours required that every command exits cleanly, the build has no warnings, no test fails or is skipped, the architecture tests of the touched assemblies pass, and every excluded test is listed with a reason. Tests are never weakened or deleted to get a pass. A failed gate sends the module back for repair a fixed number of times (three in our case) and then escalates to an engineer because the cause may lie in a requirement and not in the code. Following the ICT Center of Innovation \cite{ictcoi}, generation is kept apart from proof, and the harness, not the model, holds the gate commands, the retry budget and the workflow state. Every gate leaves an \emph{evidence record} with the commands, results, revision, and open items. With identifiers on requirements, tasks, and tests, these records trace a legacy behavior to a requirement, a milestone, a test, and a result, and progress does not depend on the memory of a model. A passed gate is thus verification, not validation: it shows that the code meets the specification-derived tests, not that they capture the intended behavior. That check comes from the legacy outputs and from people.

Where the legacy application has no tests or can no longer be run, its archived outputs serve as an executable \emph{test oracle} in two stages. A \emph{guiding set} is used during generation to check arithmetic, settle conflicts between documents and, where necessary, infer values that no input contains; agreement with it shows consistency, not independent proof. An \emph{unseen set} (held-out set) is withheld until the code is complete and used for the final validation, which shows whether inferred values hold beyond the guiding set. This check runs before any customer trial, so that the customer's time goes to what only people can judge. An output is \emph{equivalent} when it agrees with the archived value at the precision the legacy application printed, or stored. Where a recorded decision deliberately changes a value, the test asserts the new contract and a deviation ledger keeps the archived value, so that a departure is never mistaken for a regression. Finally, a CI pipeline runs build, tests, and architecture checks on a build agent and produces the installer; a failed check enters the same bounded repair loop.

\subsection{People, and adapting the framework}\label{sec:people}

Automation changes what people spend their time on, but does not remove them: engineers and domain experts decide what to keep, change, or remove, which source wins, which behavior is a defect, which inferred values are acceptable until confirmed, what ``equivalent'' means for a given output, and what a gate must prove. They also compare outputs by eye, since a model cannot know what is missing from a document it never saw. Domain expertise matters because missing engineering data cannot be derived from code (an assistant that fills the gap invents a value), the code does not say whether a behavior is a rule or a defect, and AI-written documents can be internally consistent and still wrong. Without an expert, the framework degrades gracefully, but not for free: engineers record their reasons, the oracle carries more weight, neither engineering verification nor customer acceptance replaces an independent check of the domain method, and we state this limitation where we rely on it.

Before the first line of code is generated, a team should settle which legacy outputs to collect and which to withhold, who classifies defects and ranks the sources, what the smallest independently testable part is, and what will be measured, effort included. The framework is easiest to apply to applications with a deterministic core and observable outputs, such as calculators, configurators, and report generators. For large or database-centered systems, the oracle must be data rather than reports, and a gradual replacement such as the strangler pattern \cite{fowler} is safer than a rebuild. Teams should also confirm whether source code and reports can be sent to an AI service and under which retention terms.

\section{Case Study}\label{sec:case}

We applied the framework to a VB6 sizing tool used by a machinery manufacturer's sales engineers and followed it from the source code to an installable replacement, which has passed the customer's acceptance test. The route from the first extraction agent to customer acceptance took about three months, including the customer's trial, with the team working on the project part-time. The names, operating values, and content of the report have been omitted.

\subsection{The legacy system}\label{sec:legacy}

The tool simulates a physical process in up to three stages, searches for the holding time that reaches a target condition, and selects standard equipment for a quotation, so a wrong figure becomes a wrong offer. Interface, numerical methods, and shared state were tangled together; for example, one form contained 4,064 lines and one module contained 3,779 lines, along with unbounded retries and suppressed errors. We started from the VB6 source, a few screenshots of the interface, and ten reports produced by the legacy application and its Access database. There were no written requirements and no tests, and few people still knew the rules well enough to explain them. The customer asked for an offline .NET~10/WPF application without database or Office dependency, a PDF report in the legacy layout, and a self-contained installer; we added a deterministic, cancellable calculation core and versioned reference data with recorded provenance.

\subsection{Applying the framework}\label{sec:applying}

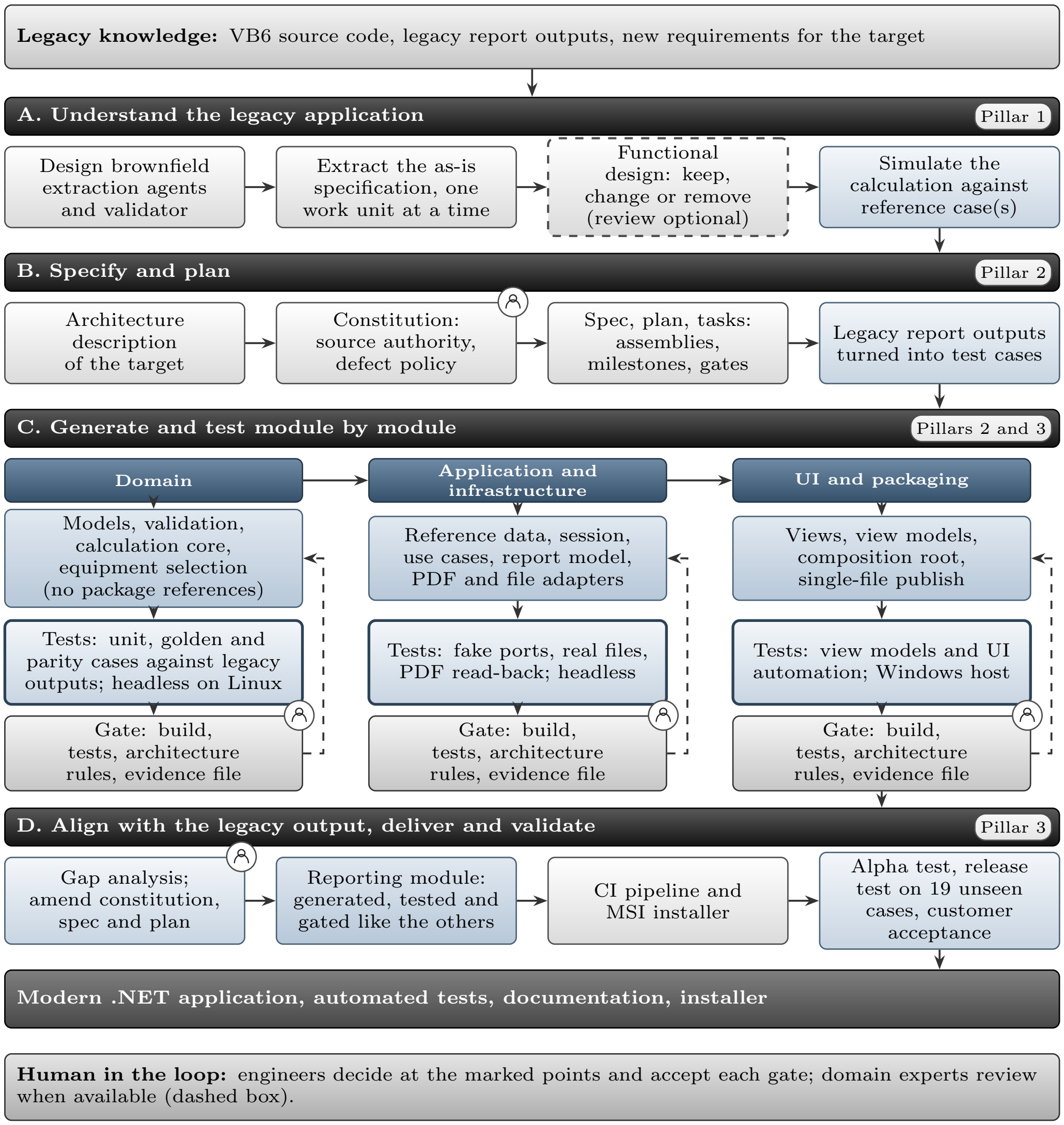
\begin{figure}[t]
\centering
\begin{adjustbox}{max width=\linewidth}
\begin{tikzpicture}
\node[fbar, minimum width=13.505cm, minimum height=0.814cm, text width=13.205cm, align=left] (in) at (6.752,-0.407) {\textbf{Legacy knowledge:} VB6 source code, legacy report outputs, new requirements for the target};

\node[fdark, minimum width=13.505cm, minimum height=0.481cm, text width=13.205cm, align=left] (hA) at (6.752,-1.424) {A. Understand the legacy application};
\node[fbx, minimum width=3.071cm, minimum height=1.036cm, text width=2.771cm] (a1) at (1.535,-2.331) {Design brownfield extraction agents and validator};
\node[fbx, minimum width=3.071cm, minimum height=1.036cm, text width=2.771cm] (a2) at (5.013,-2.331) {Extract the as-is specification, one work unit at a time};
\node[fopt, minimum width=3.071cm, minimum height=1.036cm, text width=2.771cm] (a3) at (8.492,-2.331) {Functional design: keep, change or remove (review optional)};
\node[fapp, minimum width=3.071cm, minimum height=1.036cm, text width=2.771cm] (a4) at (11.970,-2.331) {Simulate the calculation against reference case(s)};

\node[fdark, minimum width=13.505cm, minimum height=0.481cm, text width=13.205cm, align=left] (hB) at (6.752,-3.422) {B. Specify and plan};
\node[fbx, minimum width=3.071cm, minimum height=1.036cm, text width=2.771cm] (b1) at (1.535,-4.329) {Architecture description of the target};
\node[fbx, minimum width=3.071cm, minimum height=1.036cm, text width=2.771cm] (b2) at (5.013,-4.329) {Constitution: source authority, defect policy};
\node[fbx, minimum width=3.071cm, minimum height=1.036cm, text width=2.771cm] (b3) at (8.492,-4.329) {Spec, plan, tasks: assemblies, milestones, gates};
\node[fapp, minimum width=3.071cm, minimum height=1.036cm, text width=2.771cm] (b4) at (11.970,-4.329) {Legacy report outputs turned into test cases};

\node[fdark, minimum width=13.505cm, minimum height=0.481cm, text width=13.205cm, align=left] (hC) at (6.752,-5.420) {C. Generate and test module by module};
\node[fapph, font=\fontsize{6.5}{7.2}\selectfont\bfseries, inner sep=0.5pt, minimum width=3.811cm, minimum height=0.555cm, text width=3.62cm] (m1h) at (1.905,-6.087) {Domain};
\node[fappgen, minimum width=3.811cm, minimum height=1.073cm, text width=3.511cm] (m1a) at (1.905,-7.085) {Models, validation, calculation core, equipment selection (no package references)};
\node[fapptest, minimum width=3.811cm, minimum height=1.073cm, text width=3.511cm] (m1t) at (1.905,-8.418) {Tests: unit, golden and parity cases against legacy outputs; headless on Linux};
\node[fbar, minimum width=3.811cm, minimum height=0.740cm, text width=3.511cm] (m1g) at (1.905,-9.583) {Gate: build, tests, architecture rules, evidence file};
\node[fapph, font=\fontsize{6.5}{7.2}\selectfont\bfseries, inner sep=0.5pt, minimum width=3.811cm, minimum height=0.555cm, text width=3.62cm] (m2h) at (6.567,-6.087) {Application and infrastructure};
\node[fappgen, minimum width=3.811cm, minimum height=1.073cm, text width=3.511cm] (m2a) at (6.567,-7.085) {Reference data, session, use cases, report model, PDF and file adapters};
\node[fapptest, minimum width=3.811cm, minimum height=1.073cm, text width=3.511cm] (m2t) at (6.567,-8.418) {Tests: fake ports, real files, PDF read-back; headless};
\node[fbar, minimum width=3.811cm, minimum height=0.740cm, text width=3.511cm] (m2g) at (6.567,-9.583) {Gate: build, tests, architecture rules, evidence file};
\node[fapph, font=\fontsize{6.5}{7.2}\selectfont\bfseries, inner sep=0.5pt, minimum width=3.811cm, minimum height=0.555cm, text width=3.62cm] (m3h) at (11.229,-6.087) {UI and packaging};
\node[fappgen, minimum width=3.811cm, minimum height=1.073cm, text width=3.511cm] (m3a) at (11.229,-7.085) {Views, view models, composition root, single-file publish};
\node[fapptest, minimum width=3.811cm, minimum height=1.073cm, text width=3.511cm] (m3t) at (11.229,-8.418) {Tests: view models and UI automation; Windows host};
\node[fbar, minimum width=3.811cm, minimum height=0.740cm, text width=3.511cm] (m3g) at (11.229,-9.583) {Gate: build, tests, architecture rules, evidence file};

\node[fdark, minimum width=13.505cm, minimum height=0.481cm, text width=13.205cm, align=left] (hD) at (6.752,-10.526) {D. Align with the legacy output, deliver and validate};
\node[fapp, minimum width=3.071cm, minimum height=1.110cm, text width=2.771cm] (d1) at (1.535,-11.470) {Gap analysis; amend constitution, spec and plan};
\node[fappgen, minimum width=3.071cm, minimum height=1.110cm, text width=2.771cm] (d2) at (5.013,-11.470) {Reporting module: generated, tested and gated like the others};
\node[fbx, minimum width=3.071cm, minimum height=1.110cm, text width=2.771cm] (d3) at (8.492,-11.470) {CI pipeline and MSI installer};
\node[fapp, minimum width=3.071cm, minimum height=1.110cm, text width=2.771cm] (d4) at (11.970,-11.470) {Alpha test, release test on 19 unseen cases, customer acceptance};

\node[fmid, minimum width=13.505cm, minimum height=0.740cm, text width=13.205cm, align=left] (out) at (6.752,-12.728) {Modern .NET application, automated tests, documentation, installer};
\node[fhitl, minimum width=13.505cm, minimum height=0.851cm, text width=13.205cm, align=left] (hitl) at (6.752,-13.856) {\textbf{Human in the loop:} engineers decide at the marked points and accept each gate; domain experts review when available (dashed box).};

\node[fpill, anchor=east] at ($(hA.east)+(-0.1,0)$) {Pillar 1};
\node[fpill, anchor=east] at ($(hB.east)+(-0.1,0)$) {Pillar 2};
\node[fpill, anchor=east] at ($(hC.east)+(-0.1,0)$) {Pillars 2 and 3};
\node[fpill, anchor=east] at ($(hD.east)+(-0.1,0)$) {Pillar 3};
\node[badge] at ($(b2.north east)+(-0.05,0)$) {\pers};
\node[badge] at ($(m1g.north east)+(-0.05,0)$) {\pers};
\node[badge] at ($(m2g.north east)+(-0.05,0)$) {\pers};
\node[badge] at ($(m3g.north east)+(-0.05,0)$) {\pers};
\node[badge] at ($(d1.north east)+(-0.05,0)$) {\pers};

\draw[flow] (in.south) -- (hA.north);
\draw[flow] (a1.east) -- (a2.west);
\draw[flow] (a2.east) -- (a3.west);
\draw[flow] (a3.east) -- (a4.west);
\draw[flow] (a4.south) -- (a4.south |- hB.north);
\draw[flow] (b1.east) -- (b2.west);
\draw[flow] (b2.east) -- (b3.west);
\draw[flow] (b3.east) -- (b4.west);
\draw[flow] (b4.south) -- (b4.south |- hC.north);
\foreach \mn in {1,2,3} {
  \draw[flow] (m\mn h.south) -- (m\mn a.north);
  \draw[flow] (m\mn a.south) -- (m\mn t.north);
  \draw[flow] (m\mn t.south) -- (m\mn g.north);
  \draw[back] (m\mn g.east) -- ++(0.259cm,0) |- (m\mn a.east);
}
\draw[flow] (m1h.east) -- (m2h.west);
\draw[flow] (m2h.east) -- (m3h.west);
\draw[flow] (m3g.south) -- (m3g.south |- hD.north);
\draw[flow] (d1.east) -- (d2.west);
\draw[flow] (d2.east) -- (d3.west);
\draw[flow] (d3.east) -- (d4.west);
\draw[flow] (d4.south) -- (d4.south |- out.north);
\end{tikzpicture}
\end{adjustbox}
\caption{The framework applied to the case. Bands A to D follow the order of work, and the tags name the pillars of Figure~\ref{fig:framework}. Grey boxes repeat the framework steps of Figure~\ref{fig:framework}; blue-grey boxes show what was specific to this case. In band C every module is generated with its own test project and closed by a gate; a dashed arrow means that a failed gate sends the module back for repair. Person symbols mark where engineers decided or accepted, and the dashed box marks a step whose review was optional. Because of time pressure, the alpha test came before the release test, the reverse of the order the framework prescribes (Section~\ref{sec:pillar3}).}
\label{fig:case}
\end{figure}

Figure~\ref{fig:case} shows how the three pillars were applied.

\textbf{Understanding and planning.} Extraction agents, run one work unit at a time, produced 156 evidence-linked records and 27 questions that the code could not answer. The functional design then recorded what to keep, change, or remove. Simulating the described method against the reference case exposed a mismatch after the first stage, an early and cheap sign that the written method was incomplete. No specialist was available to review it, so we continued with recorded engineering decisions and let the legacy outputs carry correctness. The constitution ranked the sources, settled 23 conflicts between documents, and classified 22 legacy defects that would not be reproduced. The plan had 22 milestones and 224 tasks, and the ten legacy reports became test cases, the guiding set.

\textbf{Generation and delivery.} Work moved from the dependency-free domain through application and infrastructure to the WPF interface and packaging; the first 16 milestones ran headless on Linux. Engineers set the scope, settled conflicts, reviewed the first increment, and verified each gate, while orchestrated agents did the analysis, generation, testing, and bounded repair in between. The run was supervised, not blindly autonomous. However, green tests did not mean a finished report. Side by side with the legacy output, the PDF met few of the 25 requirements derived from the report template and generator, because the functional design had governed the layout. We amended the constitution to rank those artifacts higher and added six reporting milestones; the domain assembly was not touched. A CI pipeline builds the MSI installer.

\textbf{Alpha testing.} The framework runs the unseen set before any customer trial (Section~\ref{sec:pillar3}), but in this case time pressure reversed that order. The customer then used a trial version end to end and returned 14 must-have findings, including new requirements. The calculation core held. A few of the findings concerned legacy behaviors we had missed, such as defaults restored on a new calculation, a third pitch option, and a lower loop-length limit; most had one cause, namely that we had inferred reference data from the values that happened to occur in the ten reports. The others were new requirements, such as a logo and a plainer report layout, which the tests now assert as decided departures from the legacy output.

One finding shows how a decision gets lost. The legacy code overwrites the requested lay-off temperature (the product temperature leaving the cooling line) with the value actually reached, and prints that. Our constitution had classified the overwrite as a defect, so the new PDF printed the request; the tests passed because in every fixture the two values were equal. The customer asked for the legacy behavior to be restored. The decision was recorded but not implemented and slipped into the next trial release, and only after the engineers' re-check did a test set the two values apart.

\subsection{Results}\label{sec:results}

After the alpha findings were implemented, we ran 19 unseen legacy cases, which had played no part in development, through the completed application. This release test is back-to-back (differential) testing with archived outputs as a test oracle \cite{barr2014oracle}; every input and expected value is embedded in the test code, and checks are split by endpoint (stage temperatures, durations, throughput, rack selection, PDF fields), so a failure points to its layer. Table~\ref{tab:results} places it among the other test levels.

\begin{table}[t]
\centering
\caption{Test evidence by test level and technique, in the order gathered.}
\label{tab:results}
\footnotesize
\setlength{\tabcolsep}{3pt}
\begin{tabularx}{\linewidth}{@{}L{3.6cm}Y L{4.6cm}@{}}
\toprule
Test level and technique & Oracle & Outcome \\
\midrule
Unit, integration and architecture tests & specification, architecture rules & more than 1,500 tests; none fails or is skipped \\
Characterization tests \cite{feathers2004working} & ten legacy reports & all values, durations and racks reproduced \\
Customer alpha test & engineers, end to end & all must-have findings implemented \\
Release: back-to-back on 19 unseen cases & archived legacy outputs & temperatures and throughput exact at printed or stored precision; durations and racks \\
Metamorphic testing \cite{chen2018metamorphic} & relations between runs & all relations hold \\
Mutation analysis \cite{jia2010analysis} & faults from project history & release tests catch faults the development suite missed \\
Acceptance test & customer's engineers, release build & passed \\
\bottomrule
\end{tabularx}
\end{table}

The calculation core reproduced every archived stage temperature. That also confirms an earlier inference: the code leaves the simulation resolution implicit, and of the values we tried, only one reproduced all intermediate results of the ten reports. The unseen cases played no part in that choice. The remaining differences lay around the core. Some archived durations are unreachable by the search alone because the operator had pressed \emph{Plus 1 section} once; we infer that step only where no target lets the search stop at the archived duration. The rack capacities inferred from the ten reports under-sized one band until the unseen test cases corrected them. The test asserts the limit, and a deviation ledger keeps the archived value. Mutation analysis then showed that the development suite was weaker than its pass rate suggested: it missed a return to the inferred capacities and a reversal of the lay-off fix, which only the release tests caught. Finally, the customer's engineers ran their acceptance test on the release build, and it passed.

\subsection{What the case shows, and its limits}\label{sec:limits}

Evidence-linked recovery made decisions traceable, source ranking made conflicts resolvable, module gates contained the reporting rework, unseen outputs gave a check independent of generation, and the customer's acceptance confirmed the replacement in use. Passing tests, however, demonstrate only what their fixtures exercise. The evidence has limits. The unseen cases are correlated, since several share a quotation; the oracle is rounded to the printed precision; the operator steps and the simulation resolution are inferred, not confirmed by the manufacturer. Engineers verified the implementation, and the customer accepted the application in use; neither is an independent validation of physical correctness. No domain expert reviewed the method, effort was not measured, and this is one tool, one team and one customer. Operationally, 11 claims in the first report-gap analysis needed correction, and service limits and interrupted runs required recovery from milestone records. Because the unseen set ran after the customer's trial, the trial build still carried the inferred rack capacities that those cases later corrected.

\section{Conclusion}\label{sec:conclusion}

Our case study shows how AI-assisted modernization can recover embedded domain knowledge, recurring patterns, and business behavior while producing a validated replacement. The framework links that recovery to explicit decisions about what to preserve or change, then advances through independently testable modules. Each generation milestone ends with an increment accepted against defined build, test, and architecture criteria, so quality is assessed throughout delivery rather than deferred to final integration. We required a verified increment at every milestone because a defect that surfaces late generally costs more to locate and repair, in time and in engineers' involvement, than one caught where it is introduced \cite{boehm2005software}. Milestone gates keep a failure inside the module that caused it; in our case they confined the late reporting rework to its own milestones and left the domain core untouched. In current terms, the framework is an outer agent harness for an agentic SDLC: agents analyze, generate, test and repair, while executable gates, recorded decisions and persistent milestone state keep their work checkable and leave the decisions with people.

The framework guided the redevelopment of the VB6 tool into an installable .NET~10 application. After the customer's alpha findings were implemented, a release test on 19 unseen legacy cases reproduced every archived stage temperature and agreed on durations and equipment, and the application then passed the customer's acceptance test. These results hold within the evaluated scope and are not independent evidence of physical correctness. Within this scope, our case study shows that AI can play an important role in modernizing legacy software when guided by clear specifications, structured development processes, and systematic quality assurance. The main takeaway is that successful AI-assisted modernization is not simply about generating code faster, but about carefully turning existing knowledge into reliable, modern software.

Although AI-assisted development can significantly reduce the effort required for code generation, this does not automatically lead to a proportional reduction in total development cost. In our experience, a significant part of the effort shifts to guiding the agents, assessing generated results, correcting anomalies, and performing verification and validation. Engineering effort was not systematically measured, preventing a quantitative assessment of productivity gains. The models also add operational costs, including token consumption and the infrastructure needed to run the agent harness. AI token expenditure was approximately EUR 1,500. The goal was to establish a way of working in which AI enables the development of more advanced software, rather than merely accelerating code production and reducing costs. Its potential added value lies in shorter lead times, improved traceability, systematic quality assurance, and the preservation of existing system knowledge.
 
Further work should evaluate the framework on other applications, obtain an independent domain review, and extend the agent harness and its automated orchestration capabilities. For practitioners, the transferable lesson is to collect evidence early, make governing decisions explicit, and require a tested increment at every milestone. Archived examples validate behavior only inside their range, so reference data need their own source and their own test. A customer decision is considered implemented only when a test that failed without it passes. Our contribution is a documented route from legacy knowledge to validated delivery, together with the limits under which it was demonstrated.

\section*{Acknowledgements}

We thank the participating customer for providing the legacy source material, report artifacts, and scope confirmations that supported this case study. We also thank our colleague, Ralf van Meer at the Center of Innovation at ICT Group, for his valuable insights.

\bibliographystyle{unsrt}
\bibliography{references}

@misc{ictcoi,
  author = {{Center of Innovation, ICT Group}},
  title  = {Graph Engineering: extracted insights and planning recommendations},
  year   = {2026},
  note   = {Internal ICT Group document, not publicly available}
}

@misc{speckit,
  author = {{GitHub}},
  title  = {Spec Kit},
  year   = {2026},
  note   = {Version 1.1.0. \url{https://github.com/github/spec-kit}}
}

@misc{aws2026kiro,
  author       = {{Amazon Web Services}},
  title        = {{Kiro}: Specs},
  year         = {2026},
  howpublished = {\url{https://kiro.dev/docs/specs/}},
  note         = {Official documentation. Accessed: 2026-12-07}
}

@techreport{demirer2026writing,
  title={Writing code vs. shipping code: Productivity effects across generations of AI coding tools},
  author={Demirer, Mert and Musolff, Leon and Yang, Liyuan},
  year={2026},
  type={NBER Working Paper},
  number={35275},
  institution={National Bureau of Economic Research},
  note={\url{https://doi.org/10.3386/w35275}}
}

@phdthesis{nitin2026automating,
  title={Automating the Modernization of Legacy Software Applications},
  author={Nitin, Vikram},
  year={2026},
  school={Columbia University}
}

@misc{walsh,
  author       = {Walsh, D.},
  title        = {{VB6} to {.NET} in 2026: what we've learned migrating billions of lines of {Visual Basic}},
  howpublished = {GAPVelocity AI blog},
  year         = {2026},
  note         = {4 April 2026. \url{https://www.gapvelocity.ai/blog/vb6-to-dotnet}}
}

@article{yang2024vert,
  title={Vert: Verified equivalent rust transpilation with large language models as few-shot learners},
  author={Yang, Aidan ZH and Takashima, Yoshiki and Paulsen, Brandon and Dodds, Josiah and Kroening, Daniel},
  journal={arXiv preprint arXiv:2404.18852},
  year={2024}
}

@article{diggs2024leveraging,
  title={Leveraging LLMs for legacy code modernization: Challenges and opportunities for LLM-generated documentation},
  author={Diggs, Colin and Doyle, Michael and Madan, Amit and Scott, Siggy and Escamilla, Emily and Zimmer, Jacob and Nekoo, Naveed and Ursino, Paul and Bartholf, Michael and Robin, Zachary and others},
  journal={arXiv preprint arXiv:2411.14971},
  year={2024}
}

@misc{fowler,
  author       = {Fowler, M.},
  title        = {Strangler Fig Application},
  howpublished = {\url{https://martinfowler.com/bliki/StranglerFigApplication.html}},
  year         = {2004}
}

@article{barr2014oracle,
  title={The oracle problem in software testing: A survey},
  author={Barr, Earl T and Harman, Mark and McMinn, Phil and Shahbaz, Muzammil and Yoo, Shin},
  journal={IEEE Transactions on Software Engineering},
  volume={41},
  number={5},
  pages={507--525},
  year={2014},
  publisher={IEEE}
}

@book{feathers2004working,
  title={Working effectively with legacy code},
  author={Feathers, Michael C},
  year={2004},
  publisher={Prentice Hall}
}

@article{chen2018metamorphic,
  title={Metamorphic testing: A review of challenges and opportunities},
  author={Chen, Tsong Yueh and Kuo, Fei-Ching and Liu, Huai and Poon, Pak-Lok and Towey, Dave and Tse, TH and Zhou, Zhi Quan},
  journal={ACM Computing Surveys (CSUR)},
  volume={51},
  number={1},
  pages={1--27},
  year={2018},
  publisher={ACM, New York, NY, USA}
}

@article{jia2010analysis,
  title={An analysis and survey of the development of mutation testing},
  author={Jia, Yue and Harman, Mark},
  journal={IEEE Transactions on Software Engineering},
  volume={37},
  number={5},
  pages={649--678},
  year={2010},
  publisher={IEEE}
}

@article{galster2026harness,
  title={Harness Engineering for Agentic AI Coding Tools: An Exploratory Study},
  author={Galster, Matthias and Mohsenimofidi, Seyedmoein and Lulla, Jai Lal and Abubakar, Muhammad Auwal and Treude, Christoph and Baltes, Sebastian},
  journal={arXiv preprint arXiv:2602.14690},
  year={2026}
}

@misc{anthropic,
  author       = {{Anthropic}},
  title        = {Effective Harnesses for Long-Running Agents},
  howpublished = {Anthropic Engineering blog},
  year         = {2025},
  note         = {\url{https://www.anthropic.com/engineering/effective-harnesses-for-long-running-agents}}
}

@misc{agenticdevops,
  author       = {Silver, Amanda and Rodriguez, Mario},
  title        = {Agentic {DevOps}: Evolving Software Development with {GitHub Copilot} and {Microsoft Azure}},
  howpublished = {Microsoft Azure Blog},
  year         = {2025},
  note         = {19 May 2025. \url{https://azure.microsoft.com/en-us/blog/agentic-devops-evolving-software-development-with-github-copilot-and-microsoft-azure/}}
}

@article{boehm2005software,
  title={Software defect reduction top 10 list},
  author={Boehm, Barry and Basili, Victor R.},
  journal={Computer},
  volume={34},
  number={1},
  pages={135--137},
  year={2001},
  publisher={IEEE}
}

\end{document}